\documentclass[trackchanges]{aastex7}
\usepackage{amssymb}
\usepackage{amsmath}
\usepackage{gensymb}
\usepackage{booktabs}
\usepackage{graphicx}
\hypersetup{
  pdftitle={Colors and Optical Luminosities of Cataclysmic Variables with Negative Superhumps in Gaia DR4},
  pdfauthor={Qi-Bin Sun, Sheng-Bang Qian, Li-Ying Zhu, Qin-Mei Li},
  pdfsubject={Astrophysical Journal submission},
  pdfkeywords={Cataclysmic variable stars, Stellar accretion disks, Dwarf novae, Nova-like variable stars, Gaia}
}

\newcommand{\tabnote}[1]{%
  \par\vspace{4pt}%
  \noindent\begin{minipage}{0.94\textwidth}\footnotesize #1\end{minipage}%
}

\shorttitle{Negative Superhump Systems in Gaia DR4}
\shortauthors{Sun et al.}

\begin{document}

\title{Colors and Optical Luminosities of Cataclysmic Variables with Negative Superhumps in Gaia DR4}

\correspondingauthor{Li-Ying Zhu}

\author[0000-0003-0516-404X]{Qi-Bin Sun}	
\email{sunqibin@ynu.edu.cn}
\affiliation{Yunnan Observatories, Chinese Academy of Sciences, Kunming 650216, China}
\affiliation{University of Chinese Academy of Sciences, No. 19 A Yuquan Road, Shijingshan District, Beijing 100049, China}

\author{Sheng-Bang Qian}
\affiliation{Department of Astronomy, School of Physics and Astronomy, Yunnan University, Kunming 650091, China}
\email{}

\author{Li-Ying Zhu}
\affiliation{Yunnan Observatories, Chinese Academy of Sciences, Kunming 650216, China}
\affiliation{University of Chinese Academy of Sciences, No. 19 A Yuquan Road, Shijingshan District, Beijing 100049, China}
\email[show]{zhuly@ynao.ac.cn} 

\author{Qin-Mei Li}
\affiliation{Department of Astronomy, School of Physics and Astronomy, Yunnan University, Kunming 650091, China}
\email{}

\begin{abstract}
Negative superhumps (nSHs) in cataclysmic variables (CVs) have periods a few percent shorter than the orbital period. They are generally attributed to retrograde precession of a tilted accretion disk, but the origin of the tilt remains unclear. We use Gaia Data Release 4 (DR4) photometry and a three-dimensional dust map to compare 87 CVs with reported nSHs and 2360 comparison objects covered by the map. We correct for interstellar extinction and apply the tentative DR4 parallax bias correction to each source. The nSH systems are bluer and brighter on average. Their mean color is 0.34 mag, compared with 0.69 mag for the comparison sample. The corresponding mean values of $M_{G,0}$ are 5.98 and 9.23 mag. Most nSH systems lie in the nova-like region of the color--magnitude diagram. The concentration of nSH dwarf novae in this region persists after we exclude Z Cam stars and apply the same quality cuts to both samples. For 63 pairs matched in period irrespective of subtype, the median differences (nSH minus comparison) are $-0.405$ mag in color and $-1.436$ mag in $M_{G,0}$. The color difference decreases when we also match in absolute magnitude. For the comparison CVs, an empirical fit of orbital period to corrected color and absolute magnitude gives a residual standard deviation of 0.26 in $\ln P$. These results are consistent with stronger optical emission from a hot disk or a higher accretion state, although variability and selection effects may also contribute.
\end{abstract}


\vspace*{-7pt}\section{Introduction}

Cataclysmic variables (CVs) are semidetached binaries in which a secondary filling its Roche lobe transfers matter to a white dwarf through the inner Lagrangian point \citep{warner1995cat,ritter2003catalogue}. In hydrogen-rich CVs, the secondary is usually a late-type star. If the magnetic field of the white dwarf is weak, the transferred matter forms an accretion disk. The interaction between the gas stream and the disk can be used to study mass transfer and disk evolution. Some CVs show a photometric modulation with a period a few percent shorter than the orbital period. This modulation, known as a negative superhump (nSH), is usually attributed to retrograde nodal precession of a tilted disk \citep{harvey1995superhumps,patterson1999permanent,wood2009sph,smak2009origin}. In this model, the radius at which the stream strikes the disk varies periodically, giving rise to a variation in the luminosity of the impact region \citep{1985Osaki,whitehurst1991superhumps,vogt1982z,wood2011v344}.

The origin of the disk tilt, the mechanism sustaining retrograde precession, and the role of nSHs in CV evolution remain uncertain. For many years, nSHs were known in only a few dozen CVs. Their small amplitudes and periods close to the orbital period make them difficult to detect in ground-based observations interrupted by daylight and weather. Long, high-cadence light curves from the Transiting Exoplanet Survey Satellite \citep[TESS,][]{Ricker2015journal} allow us to follow nSHs through changes in accretion state \citep{Bruch2022,Bruch2023,BruchIII,Bruch2024ApJS,2024AJ....168..121B,2026ApJ..1003..166L,2026ApJ..1000..209O,2025ApJATCNC,2026ApJV803,2026arXiv260910966S,2026arXiv260912461S}. In the dwarf nova AH Her, the variation in nSH amplitude over the outburst cycle provides a test of disk thermal instability models \citep{2023arXiv230911033S}. During the transition from an IW And-type cycle to a classical standstill, \citet{Sun2025} found a decrease in the nSH period consistent with disk expansion. In eclipsing CVs, variations in nSH amplitude and frequency can be compared with changes in eclipse depth and timing to trace disk precession \citep{SunEclipse,Sun2024}. In both the intermediate polar TV Col and the dwarf nova HS 2325+8205, the eclipse depth varies on two periods, one close to the disk precession period and the other about half as long \citep{2024arXiv240704913S,Sun2024ApJ}. The presence of both periods further constrains the disk geometry. Retrograde apsidal precession of an eccentric disk may also produce a photometric period shorter than the orbital period \citep{Vallet2026}. Which mechanism operates in individual systems remains uncertain.

Combining new TESS detections with previous reports, \citet{Bruch2026} compiled a catalog of 110 nSH systems covering several CV subtypes and a wide range of orbital periods. We use this catalog to investigate whether CVs with reported nSHs differ systematically from other CVs in color and absolute magnitude. Gaia photometry and parallaxes provide a common basis for this comparison \citep{Abril2020,Abrahams2022}. Interstellar reddening varies with direction and distance. Absolute magnitudes also depend on the Gaia parallax zero point, which is modeled as a function of magnitude, color, and sky position. These effects may differ between the two samples in a magnitude-limited survey. We use Gaia Data Release 4 (DR4) and the 3-D dust map of \citet{Edenhofer2024} to account for both effects. Section~2 describes the samples, corrections, and period data. Section~3 presents the distributions, matched comparisons, and tests using uncorrected photometry and an alternative dust map. Section~4 discusses disk precession, optical emission, and selection effects. Section~5 summarizes our results.


\section{Sample Selection and Catalog Matching}

\subsection{Negative Superhump Systems and Other Comparison CVs}
We selected the 110 nSH systems listed in Table 1 of \citet{Bruch2026} and cross-matched them with the International Variable Star Index \citep[VSX,][]{Watson2006} to apply uniform positional criteria. With the four exceptions described below, both samples are classified using VSX. The orbital periods of the nSH systems range from 0.286 hr (AM CVn) to 9.177 hr (SY Cnc). We selected the comparison sample from the remaining CVs and CV candidates in the same VSX list, which contains 20261 entries (9255 in the northern hemisphere and 11006 in the southern hemisphere).

We classify both samples according to VSX. For composite labels, UG (dwarf nova) takes precedence over NL (nova-like variable), followed by DQ (intermediate polar) and AM (polar). We classify the remaining objects with labels beginning with N (including NA) as novae and group the others, including generic CVs, separately. Among dwarf novae, any label containing UGZ denotes a Z Cam star. Otherwise, UGSU, UGER, or UGWZ denotes an SU UMa star and UGSS or generic UG a U Gem star.
After excluding non-CVs and objects with conflicting classifications and applying the Gaia quality cuts described below, we retain 3450 comparison objects. Together with the 110 nSH systems, they form a parent sample of 3560 sources.


\begin{table*}[t]
\centering
\caption{The 110 Systems with Reported Negative Superhumps: Sample Flags and Corrected Photometry for the First Ten}
\label{tab:nsh_catalogue}
\small
\setlength{\tabcolsep}{3.2pt}
\begin{tabular}{rllrrrrrl}
\hline\hline
No. & Name & VSX type & $P_{\rm orb}$ & $\varpi_{\rm corr}$ & $G_0$ & $(G_{\rm BP}-G_{\rm RP})_0$ & $M_{G,0}$ & Flag \\
 & & & (hr) & (mas) & (mag) & (mag) & (mag) & \\
\hline
1 & OR And & NL/VY & 3.2566 & $0.782\pm0.012$ & -- & -- & -- & C \\
2 & PX And & NL/VY+E & 3.5125 & $1.369\pm0.019$ & 14.945 & 0.393 & 5.627 & C \\
3 & V455 And & UGWZ/DQ+E+ZZ/GWLIB & 1.3514 & $13.170\pm0.028$ & 16.044 & 0.449 & 11.642 & C \\
4 & V704 And & NL/VY & 3.7018 & $2.464\pm0.035$ & 16.336 & 0.432 & 8.294 & Q \\
5 & V603 Aql & Nova & 3.3168 & $3.188\pm0.009$ & 11.960 & 0.087 & 4.478 & M \\
6 & BF Ara & UGSU & 2.0203 & $1.997\pm0.045$ & 17.575 & 0.704 & 9.077 & C \\
7 & TT Ari & NL/VY & 3.3012 & $4.069\pm0.010$ & 10.825 & -0.025 & 3.872 & C \\
8 & KR Aur & NL/VY & 3.9065 & $2.411\pm0.129$ & 18.522 & 0.792 & 10.433 & C \\
9 & LS Cam & NL & 3.4165 & $0.551\pm0.025$ & -- & -- & -- & C \\
10 & V623 Cam & NL/VY & 3.5448 & $1.077\pm0.012$ & 14.399 & 0.131 & 4.561 & C \\
\hline
\end{tabular}

\vspace{4pt}
\begin{minipage}{0.95\textwidth}\footnotesize Names and orbital periods follow \citet{Bruch2026}; types follow VSX. The VSX classification code NA is grouped with the broader class Nova in this table. Parallaxes refer to the adopted Gaia DR4 candidates and are corrected with the per-source \texttt{tentative\_parallax\_bias}; the quoted uncertainties are the original DR4 measurement errors only and do not include bias-model systematics. $G_0$, $(G_{\rm BP}-G_{\rm RP})_0$, and $M_{G,0}$ additionally use foreground extinction from the 3-D map of \citet{Edenhofer2024}; a dash means that the star lies outside the main map's calibrated radial range and is omitted from the corrected photometric analysis. The selection flag refers to the original common sample: C=passes (94 systems, one also marked Z); Q=single candidate failing a basic cut (10); M=multiple candidates, with the nearest listed provisionally (6, one also failing a basic cut); Z=unresolved Zwicky Transient Facility (ZTF) designation. Only the first ten rows are printed; all 110 rows and additional raw and corrected columns are provided in the machine-readable Table 1 (\texttt{table1\_mrt.txt}).
\end{minipage}
\end{table*}

\subsection{Gaia Matches and Corrected Photometry}\label{sec:photometry}
We use the mean photometry from Gaia DR4. A search of the ESA Archive table \texttt{gaiadr4.gaia\_source} \citep{2016A&A...595A...1G,Gaia2026,Fabricius2026} within $2.16^{\prime\prime}$ of each VSX position gives candidate counterparts at 13,995 positions. To account for proper motion, we extend the search radius to $6^{\prime\prime}$ and propagate the candidate positions from epoch 2017.5 to J2000.0. This procedure yields 38 additional matches within $2.16^{\prime\prime}$ at that epoch. Uncertainties in the input epochs, the tangent-plane approximation, and the finite search radius limit the completeness of the matches. For V455 And, for example, the separation decreases from $2.67^{\prime\prime}$ to $0.038^{\prime\prime}$ after propagation. The DR4 source identifier, 1920126431748251776, agrees with the Gaia Early Data Release 3 (EDR3) identifier given by \citet{Abrahams2022}. The uncorrected DR4 parallax is $13.106\pm0.028$ mas.

All 110 nSH systems have DR4 candidates in the electronic catalog (Table~\ref{tab:nsh_catalogue}). In the six fields with two candidates, we adopt the source closer to the VSX position at the DR4 epoch. We exclude these six tentative identifications from pair matching.
Following \citet{Lindegren2026}, we use the mean photometry of each counterpart and the DR4 \texttt{tentative\_parallax\_bias} for that source. The corrected parallax and distance are
\begin{equation}
\begin{split}
\varpi_{\rm corr}&=\varpi-\texttt{tentative\_parallax\_bias},\\
d_{\rm corr}/{\rm pc}&=1000/(\varpi_{\rm corr}/{\rm mas}).
\end{split}
\end{equation}
All 3560 sources have finite negative biases, with medians of $-0.0574$ mas for the 110 nSH systems and $-0.0513$ mas for the 3450 comparison objects. The correction thus increases each parallax. We examine the effect of this tentative correction in Appendix~\ref{app:robust}.

We estimate the extinction at the distance inferred from the observed parallax using version 1 of the 1.25 kpc three-dimensional dust map of \citet{Edenhofer2024}. We convert the map values to reddening using $E(B-V)=(2.8/3.1)E_{\rm ZGR23}=0.903226E_{\rm ZGR23}$ ($A_V=2.8E_{\rm ZGR23}$, $R_V=3.1$). We adopt the temperature-independent coefficients $A_G=2.364E(B-V)$ and $E(G_{\rm BP}-G_{\rm RP})=1.261E(B-V)$ from the simple calibration in \texttt{extinction\_coefficient}~v1.8. The corrected color and absolute magnitude are then given by
\begin{equation}
\begin{split}
C_0&=(G_{\rm BP}-G_{\rm RP})-E(G_{\rm BP}-G_{\rm RP}),\\
M_{G,0}&=G-A_G-5\log_{10}\!\left(\frac{d_{\rm corr}}{10\,{\rm pc}}\right).
\end{split}
\end{equation}
Here $G_0=G-A_G$ is the extinction-corrected apparent magnitude, $C_0$ the dereddened color, and $M_{G,0}$ the corrected absolute magnitude. Since we query the map at the inverse of the observed parallax, the parallax correction leaves $C_0$ unchanged and affects only $M_{G,0}$. We also retain the uncorrected values $C=G_{\rm BP}-G_{\rm RP}$ and $M_G=G-5\log_{10}(d/10\,{\rm pc})$.

At the distances inferred from the observed parallaxes, the main dust map covers 87 nSH systems and 2360 comparison objects. Of these, 77 nSH systems and all 2360 comparison objects satisfy the Gaia quality and unique-match criteria. We use this fixed sample to select pairs. For the nSH period distribution, we adopt the orbital periods of \citet{Bruch2026}. For the comparison sample, we take periods and timescales from the TESS catalog of \citet{Dag2026} (hereafter CCC) and VSX. We use numerical VSX periods for pair matching. Appendix~\ref{app:robust} describes the map coverage, selection criteria, period definitions, and sensitivity tests in detail.

\renewcommand{\thetable}{\arabic{table}}
\setcounter{table}{1}

\section{Results}

\subsection{Sky Distribution}
\begin{figure*}[!ht]
\centering
\includegraphics[width=.70\textwidth]{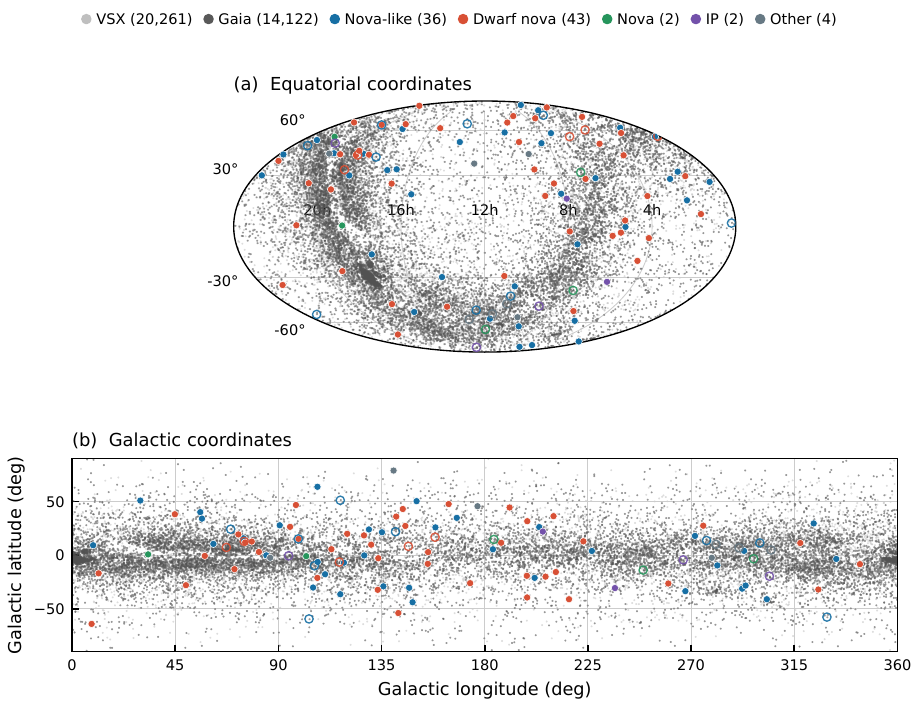}
\caption{Sky distribution in (a) equatorial and (b) Galactic coordinates. Gray points represent the 20,261 VSX entries, with the 14,122 entries having a candidate counterpart in Gaia DR2, DR3, or DR4 shown in dark gray. Filled colored circles denote the 87 nSH systems covered by the main dust map and open circles the 23 systems outside its coverage.}\label{fig:1}
\end{figure*}

Figure~\ref{fig:1} shows the sky distribution of the parent catalog. Filled and open symbols denote the 87 nSH systems within the main dust map and the 23 outside it, respectively. The primary nSH sample contains 61 northern and 26 southern systems, compared with 1229 northern and 1131 southern comparison objects. Given this northern excess, we also report the median color difference for period-matched pairs in each hemisphere. Variations in crowding, extinction, and survey coverage preclude a space density estimate from these maps.

\subsection{Corrected Color and Absolute Magnitude by CV Subtype}\label{sec:cmd}
\begin{figure*}[!ht]
\centering
\includegraphics[width=.96\textwidth]{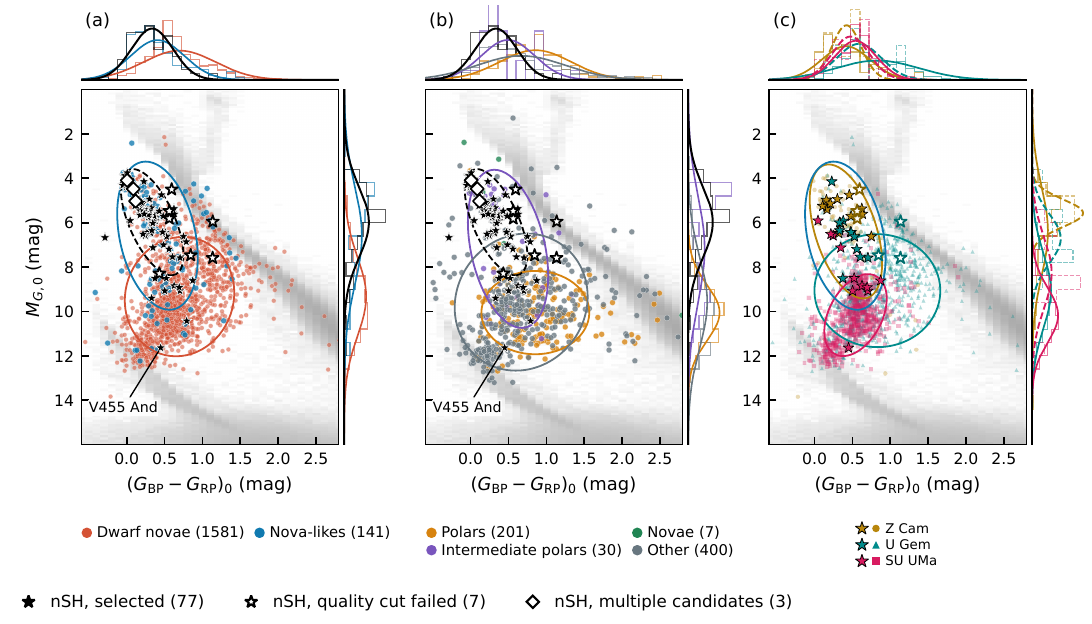}
\caption{Corrected color--magnitude diagram for 87 nSH systems and 2360 comparison CVs. Panels (a) and (b) compare nSH systems with dwarf novae and nova-like variables and with the remaining groups, respectively. Black stars denote the 77 nSH systems meeting the common criteria, open stars the seven failing the quality cuts, and diamonds the three with multiple candidates. Colored histograms, Gaussian curves, and solid ellipses represent comparison stars, and black histograms, curves, and dashed ellipses represent nSH systems. Each ellipse encloses 68\% of a bivariate normal distribution. Histograms have unit area and bin widths of 0.12 mag in color and 0.6 mag in absolute magnitude. Only points are shown for the seven novae. Panel (c) shows Z Cam (gold), U Gem (teal), and SU UMa (magenta) stars. Small points and solid ellipses represent comparison stars, and star symbols denote nSH systems as in (a,b). The blue ellipse represents comparison nova-like variables. In panel (c), marginal histograms and curves are solid for comparison stars and dashed for nSH systems. The gray background shows $\ln(1+N)$ in 0.1 mag bins for 431,062 DR4 field stars (see text). Their uncorrected photometry is shown for reference only.}\label{fig:2}
\end{figure*}

Figure~\ref{fig:2} compares the corrected colors and absolute magnitudes of 87 nSH systems with those of 2360 comparison CVs and candidates, grouped by subtype in panels (a) and (b). Each comparison ellipse is centered on the mean $(C_0,M_{G,0})$. Its semiaxes are the principal-axis standard deviations multiplied by $\sqrt{-2\ln(0.32)}$, enclosing 68\% of a bivariate normal distribution. In panels (a,b), the marginal Gaussian curves use the means and standard deviations in Table~\ref{tab:2}.

The nSH systems are systematically bluer and brighter than the comparison objects. The median colors of the two samples are 0.301 and 0.595 mag, respectively, and the median values of $M_{G,0}$ are 5.63 and 9.53 mag. Two-sample Kolmogorov--Smirnov (KS) tests give $D=0.377$ for color and $D=0.691$ for absolute magnitude, with $p<10^{-10}$ in both cases.

Of the groups listed in Table~\ref{tab:2}, the nSH systems have the bluest mean color and the smallest color dispersion. Their mean color is 0.336 mag, with a standard deviation of 0.274 mag. The closest mean color is that of the nova-like variables (0.407 mag). We omit novae from the comparison of mean absolute magnitudes because this group contains only seven objects. Among the remaining groups, the nSH systems are the brightest on average, with a mean $M_{G,0}$ of 5.980 mag, followed by the nova-like variables at 6.587 mag (Table~\ref{tab:2}).

The mean differences are smallest between nSH systems and nova-like variables. Subtracting the mean for the nova-like variables from that for the nSH systems gives $-0.071\pm0.042$ mag in color and $-0.607\pm0.253$ mag in $M_{G,0}$. The uncertainties are the standard errors of the differences between independent means. The differences are larger for dwarf novae and polars (Table~\ref{tab:2}).

The difference is also evident in the observed photometry (Figure~\ref{fig:C1}a). The median $G$ magnitudes are 14.67 and 18.71 mag for the nSH and comparison samples, respectively. Their median distances after the parallax correction are 557 and 611 pc. The distance distributions are similar (KS $D=0.094$, $p=0.42$), whereas the absolute magnitude distributions differ considerably (Figure~\ref{fig:3}c,d). At uncorrected inverse-parallax distances of 347--1640 pc, the median observed color is 0.43 mag for 87 nSH systems (75 in the primary sample) and 0.76 mag for 2422 comparison objects ($p=1.4\times10^{-11}$). LZ Mus, with uncorrected $M_G=1.30$ mag and a parallax significance of only $1.8\sigma$, lies outside the map and enters only the uncorrected parent sample statistics.

\begin{table*}[!ht]
\centering
\caption{Corrected Means and Sample Standard Deviations in Figure~\ref{fig:2}}\label{tab:2}
\begin{tabular}{lrrrrr}
\hline\hline
Group & $N$ & $\overline{C_0}$ & $s_{C_0}$ & $\overline{M_{G,0}}$ & $s_{M_{G,0}}$\\
\hline
\csname @@input\endcsname table2.tex 
\hline
\end{tabular}
\tabnote{For the 87 nSH systems and 2360 comparison stars covered by the main dust map, we correct the absolute magnitudes for extinction and parallax bias. The statistics include objects outside the plotted ranges and are calculated from unrounded values.}
\end{table*}

Most nSH systems lie within the ellipse defined by the comparison nova-like variables. The ellipse contains 80 of the 87 nSH systems, including 72 of the 77 that meet the common selection criteria. Among dwarf novae, 40 of 43 nSH systems (93.0\%) lie within the ellipse, compared with 595 of 1581 comparison stars (37.6\%). The difference is 55.39 percentage points. We use the ellipse to quantify the overlap between the groups, without reclassifying individual objects. The fraction for the 43 nSH dwarf novae includes all 37 that meet the common selection criteria and the six that fail the quality cuts.

The fraction of nSH dwarf novae within the nova-like ellipse is higher than that of the comparison stars in each of the three subtypes (Figure~\ref{fig:2}c). Z Cam stars account for 19 of the 40 nSH dwarf novae inside the ellipse. For this subtype, 19 of 19 nSH systems (100\%) and 76 of 88 comparison stars (86.4\%) lie inside. The corresponding fractions are 11/13 (84.6\%) and 327/897 (36.5\%) for U Gem stars and 10/11 (90.9\%) and 192/596 (32.2\%) for SU UMa stars. Thus, most Z Cam stars in both samples lie in the nova-like region, whereas the fractions differ considerably for the other two subtypes. Given the small number of nSH systems in each subtype (11--19), these percentages are only descriptive. The upper and right panels of Figure~\ref{fig:2}c show the marginal distributions for the comparison stars (solid lines) and nSH systems (dashed lines). Among the comparison stars, Z Cam stars are the bluest and brightest on average, U Gem stars have the broadest color distribution, and SU UMa stars are the faintest. The nSH systems are brighter in all three subtypes and bluer in the U Gem and SU UMa subtypes. The two color distributions largely overlap for Z Cam stars. For reference, the gray background shows 431,062 DR4 field stars with parallaxes greater than 10 mas, measured $G$ magnitudes and colors, parallax signal-to-noise ratios above five, and RUWE below 1.4. We bin their uncorrected colors and magnitudes in intervals of 0.1 mag. These stars do not enter the comparison of the corrected CV samples.

Six nSH dwarf novae fail the quality cuts applied to the comparison sample. Of the 37 nSH dwarf novae that pass these cuts, 36 (97.3\%) lie within the nova-like ellipse, compared with 595/1581 comparison stars (37.6\%). After excluding stars classified as Z Cam in VSX, the fractions are 21 of 24 (87.5\%) and 519/1493 (34.8\%), respectively. Applying both restrictions gives 20 of 21 (95.2\%) for the nSH systems and 519 of 1493 (34.8\%) for the comparison stars. Thus, the higher fraction among nSH dwarf novae persists in all three cases.

\subsection{Distribution of Catalog Periods}\label{sec:periods}
\begin{figure*}[!ht]
\centering
\includegraphics[width=.96\textwidth]{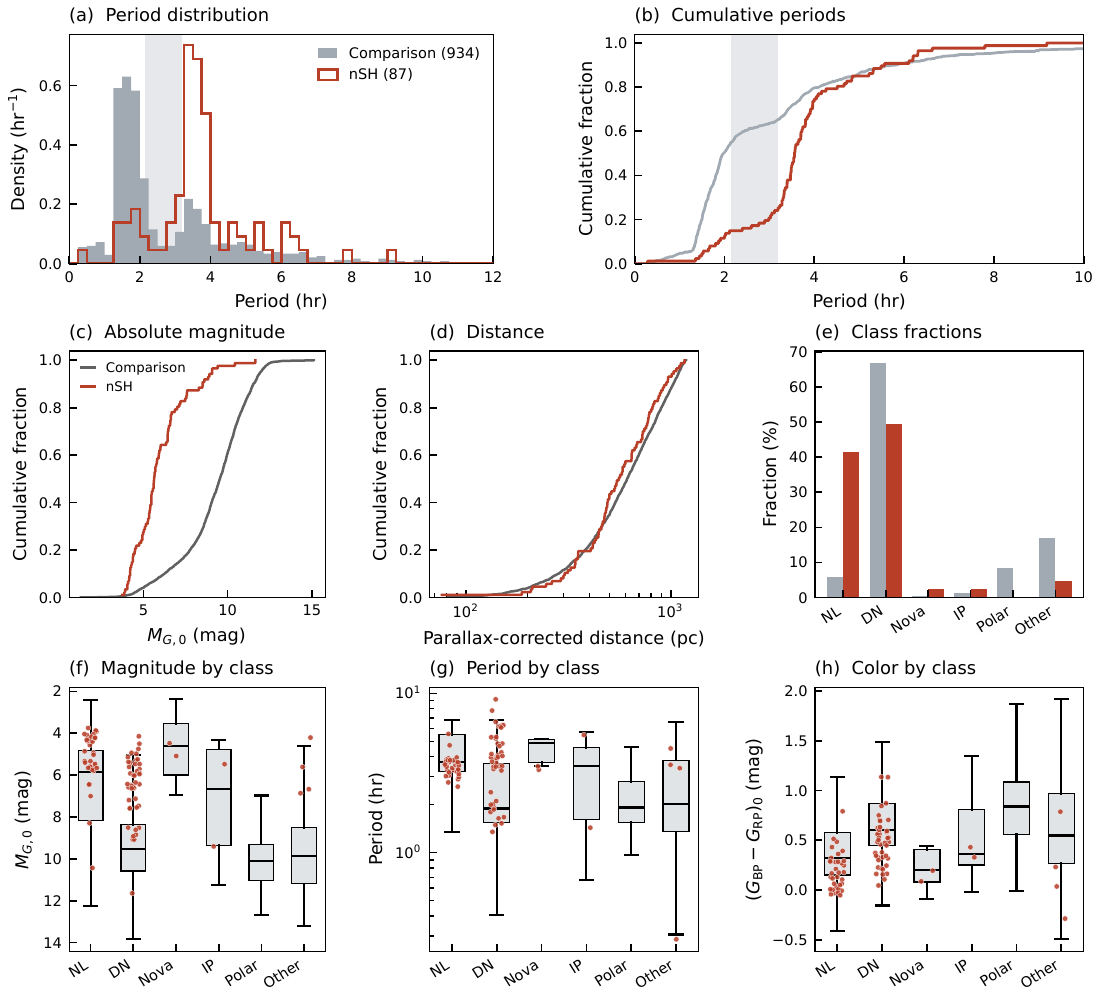}
\caption{Distributions of 87 nSH systems (red) and 2360 comparison objects (gray). Panels (a,b) show the probability density (0.25 hr bins) and cumulative distribution of 87 orbital periods and 934 comparison timescales. Shading indicates the period gap. Panels (c,d) show cumulative distributions of $M_{G,0}$ and parallax-corrected distance. Panel (e) gives the adopted class fractions. Panels (f--h) show $M_{G,0}$, period, and color by class. Boxes mark comparison quartiles and medians. Whiskers extend to the outermost points within 1.5 interquartile ranges of the box edges. Comparison outliers are omitted. NL, DN, and IP denote nova-like variables, dwarf novae, and intermediate polars.}\label{fig:3}
\end{figure*}

Most nSH systems have orbital periods above the period gap, for which we adopt $2.15\leq P/{\rm hr}<3.18$ \citep{Knigge2006}. Their median period is 3.56 hr (13 below, eight in, and 66 above the gap). For the 934 comparison objects with adopted timescales, the median is 1.98 hr (515 below, 94 in, and 325 above the gap, Figure~\ref{fig:3}a,b). Replacing CCC proxies with numerical VSX periods where available leaves 924 comparison objects with a median catalog period of 1.97 hr. Appendix~\ref{app:population} gives the distributions by subtype.

\subsection{Comparison among CV Subtypes}
Nova-like variables are more common in the nSH sample than in the comparison sample, accounting for 36 of 87 systems (41.4\%) and 141 of 2360 objects (6.0\%), respectively. The corresponding numbers for dwarf novae are 43 (49.4\%) and 1581 (67.0\%). The nSH sample also contains two intermediate polars, two novae, and four other objects, but no polars. The comparison sample includes 201 polars, 30 intermediate polars, seven novae, and 400 other objects (Figure~\ref{fig:3}e).

The nSH systems are brighter and bluer within both major subtypes, although the differences are smaller than for the full samples. For nova-like variables, the median $M_{G,0}$ values are 5.18 and 5.83 mag for the nSH and comparison samples, respectively. Their median colors are 0.15 and 0.33 mag and their median periods are similar (3.54 and 3.71 hr). For dwarf novae, the corresponding medians are 6.43 and 9.52 mag in $M_{G,0}$ and 0.48 and 0.60 mag in color. The substantial difference in median period (3.92 and 1.89 hr) complicates the luminosity comparison (Figure~\ref{fig:3}f--h). Both subtype fractions and period distributions may affect the measured offsets. The two nSH intermediate polars, DW Cnc and TV Col, have colors of 0.33 and 0.43 mag. Their number is too small to constrain the incidence of nSHs in magnetic CVs.

\subsection{Color and Absolute Magnitude at Comparable Catalog Periods}\label{sec:matched}
\begin{figure*}[!ht]
\centering
\includegraphics[width=.98\textwidth]{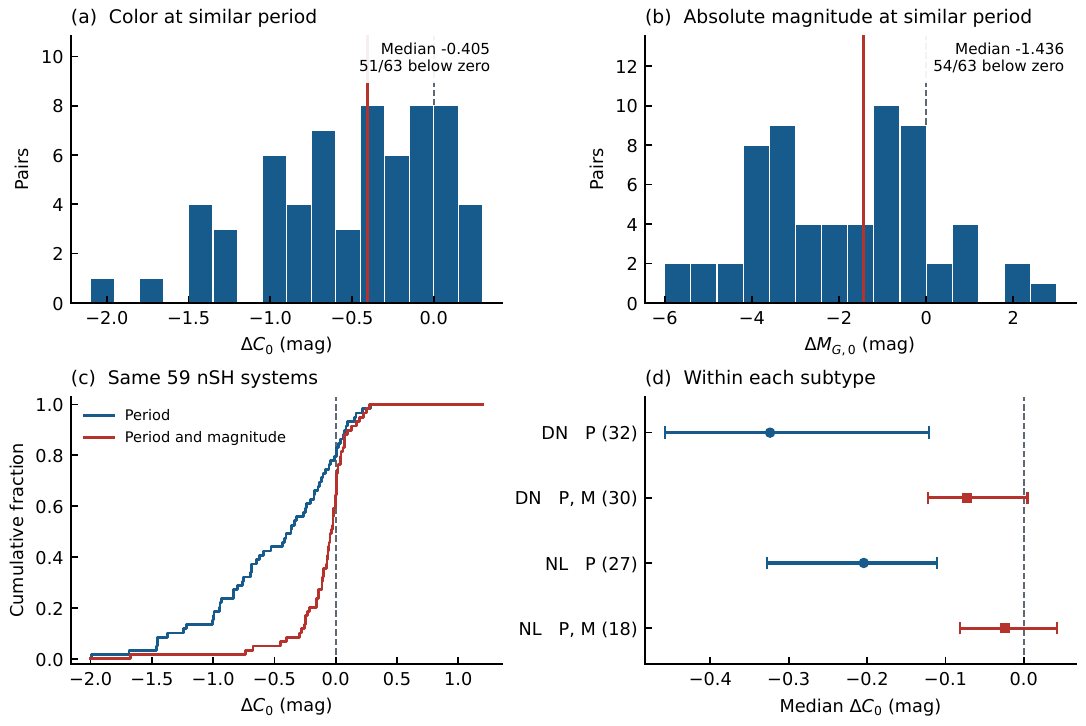}
\caption{Photometric differences (nSH minus comparison) after correction. Negative values indicate a bluer or brighter nSH system. Panels (a,b) show 63 pairs matched in period irrespective of subtype. Red lines mark medians and dashed lines indicate zero. Panel (c) shows cumulative color differences for the same 59 nSH systems before and after matching in $M_{G,0}$. Panel (d) compares dwarf novae (DN) and nova-like variables (NL) matched separately in period alone (circles) or in period and absolute magnitude (squares). Numbers give pair counts. Error bars show conditional 95\% bootstrap intervals for fixed pairs.}\label{fig:4}
\end{figure*}

The nSH systems remain bluer and brighter at comparable catalog periods. For the 63 period-matched pairs, the median differences (nSH minus comparison) are $-0.405$ mag in color (conditional 95\% interval $[-0.686,-0.236]$ mag) and $-1.436$ mag in $M_{G,0}$ ($[-2.974,-0.912]$ mag). The nSH system is bluer in 51 pairs and brighter in 54 (Figure~\ref{fig:4}a,b). Only 24 of the 63 pairs belong to the same broad adopted class. Repeating the matching within each class still gives matches for all 63 nSH systems, with median differences of $-0.228$ mag in color and $-0.961$ mag in $M_{G,0}$.

Requiring numerical VSX periods of 1--10 hr in the common sample leaves 63 nSH systems and 734 potential comparison stars, with median periods of 3.54 and 1.93 hr, respectively. We use each star at most once. For periods in hours, we define $p_n=\ln(P_n/P_c)/\ln(1.10)$ and $b_n=(M_{G,0,n}-M_{G,0,c})/(0.5\,{\rm mag})$. We require $|p_n|\leq1$ for all pairs and $|b_n|\leq1$ for joint matching. We maximize the number of pairs and then minimize $\sum p_n^2$ or $\sum(p_n^2+b_n^2)$, respectively. Negative differences indicate a bluer or brighter nSH system. Intervals derived from 20{,}000 bootstrap resamples of the fixed pairs exclude uncertainties in measurements, extinction, and matching.

For the same 59 nSH systems, the median color difference changes from $-0.364$ mag for pairs matched in period alone to $-0.033$ mag for pairs matched in both period and absolute magnitude (Figure~\ref{fig:4}c). The conditional 95\% interval for the latter difference, $[-0.070,+0.0004]$ mag, includes zero. The change of $+0.331$ mag has a joint bootstrap interval of $[+0.155,+0.624]$ mag. Only three nSH systems retain the same comparison star under both criteria. Restricting the joint matching to stars in the same broad adopted class leaves 50 nSH systems. Their median color difference is $-0.042$ mag, with a conditional 95\% interval of $[-0.095,+0.001]$ mag, which includes zero. This interval also assumes fixed pairs and excludes uncertainty in the choice of comparison stars.

Within each subtype, the nSH systems are bluer and brighter at similar periods. The color difference is larger for dwarf novae. In 26 of the 32 dwarf nova pairs, the nSH system is bluer. The median differences are $\Delta C_0=-0.324$ mag and $\Delta M_{G,0}=-0.959$ mag. For the 27 nova-like pairs, the corresponding medians are $-0.204$ and $-1.029$ mag. Matching also in $M_{G,0}$ reduces the color differences to $-0.073$ mag for 30 dwarf nova pairs and $-0.024$ mag for 18 nova-like pairs. The conditional 95\% intervals include zero for both dwarf novae ($[-0.122,+0.005]$ mag) and nova-like variables ($[-0.082,+0.042]$ mag). Both intervals assume fixed pairs and exclude measurement, extinction, and selection uncertainties. Figure~\ref{fig:4}c uses the same targets throughout, whereas Figure~\ref{fig:4}d includes all available pairs under each criterion.

\section{Discussion}
\subsection{Disk precession and the nSH sample}
Negative superhumps are generally attributed to retrograde nodal precession of an accretion disk tilted relative to the orbital plane \citep{harvey1995superhumps,patterson1999permanent,wood2009sph,wood2011v344}. In hydrodynamical models, the gas stream strikes the surface of the tilted disk at different radii. The impact region crosses the visible face of the disk once per orbit. Changes in its projected position and depth in the potential well give rise to the observed variation in bright-spot luminosity \citep{Wood2007ApJ...661.1042W,wood2009sph}. How the tilt develops and persists is still uncertain \citep{Bruch2026,Vallet2026}. \citet{smak2009origin} proposed that a tilted disk alters the irradiation of the secondary and hence the vertical velocity of the gas stream. The resulting stream impact can in turn maintain the disk tilt. In smoothed particle hydrodynamics simulations, \citet{Montgomery2012} found that initially coplanar, nonmagnetic disks could become tilted without an imposed magnetic or radiative torque. The stream then flowed above and below the disk rim, and the resulting lift was proposed as a possible cause of the tilt. \citet{thomas2015emergence} extended the magnetic tilt instability model of \citet{Lai1999} and showed that a white dwarf with a kilogauss magnetic field can produce a tilted disk undergoing retrograde precession if the magnetic dipole is inclined to the spin axis and the spin axis is inclined to the orbital angular momentum. More than one of these mechanisms may operate in a given system. An alternative explanation involves an eccentric disk. \citet{Vallet2026} showed that pressure can drive retrograde apsidal precession, with the direction of precession depending on disk radius and temperature. In systems with low mass ratios, the 3:1 resonance may also affect the disk evolution if the resonance radius lies within the disk. Observational tests of this model are still limited, and the expected waveform has yet to be specified. The tilted-disk model remains the most widely accepted interpretation of nSHs \citep{Bruch2026}. 

The Gaia mean magnitudes and colors do not directly measure the disk orientation or inclination, precession phase, magnetic field strength or dipole inclination of the white dwarf, or mass-transfer rate. Of the 87 nSH systems, 36 are nova-like variables and 43 are dwarf novae. Two are classified as intermediate polars in the Bruch (2026) catalog and none as polars. The remaining six are novae or other CVs. Although nova-like variables and dwarf novae are usually regarded as nonmagnetic, their optical classifications place little constraint on the field strength of the white dwarf. The two intermediate polars, DW Cnc and TV Col, indicate that nSHs can occur in magnetic CVs, but their number is too small to estimate the incidence. Moreover, kilogauss fields such as those considered by \citet{thomas2015emergence} are difficult to detect through Zeeman splitting and may be common. The predominance of disk-accreting nova-like variables and dwarf novae is therefore consistent with a disk origin for nSHs but does not distinguish magnetic torques from stream feedback or lift.

The concentration of nSH dwarf novae in the nova-like region of the color--magnitude diagram extends to U Gem and SU UMa stars and persists after the exclusion of Z Cam stars (Section~\ref{sec:cmd}). This overlap may be related to the accretion state in which nSHs are detected. In dwarf novae, high states can contribute substantially to the mean Gaia flux \citep{Abril2020}. The nSH detections, Gaia observations, and adopted optical classifications need not refer to the same accretion state. The blue colors and high optical luminosities are consistent with higher rates of disk accretion and mass transfer from the secondary. If an increase in the mass-transfer rate favors disk tilting through stream impact, the observed trend would lend qualitative support to the mechanism proposed by \citet{Montgomery2012}. A disk tilt can itself affect the stream impact, heating, and irradiation. The present data cannot establish the direction of this relation, and observational selection may also contribute.

\subsection{Why are nSH systems bluer and brighter?}
After correction for extinction and parallax bias, nSH systems are bluer and brighter at comparable periods among both dwarf novae and nova-like variables (Sections~\ref{sec:cmd}--\ref{sec:matched}). Restricting the pairs to the same broad adopted class changes the size of the differences but leaves their signs unchanged. A larger optical contribution from a hot accretion disk could account for both differences. At a higher mass-transfer rate, the disk becomes hotter and more luminous. The stronger blue continuum dilutes the light of the cool secondary, making the system bluer. In a tilted disk, the stream can strike the disk surface well inside the outer rim. The impact occurs deeper in the gravitational potential of the white dwarf and may enhance the optical flux, possibly at blue wavelengths \citep{Wood2007ApJ...661.1042W}. Heating by the penetrating stream and changes in the thermal and viscous structure of the disk may also affect the light curve \citep{kimura2020thermal}. 

For the same 59 nSH systems, matching also in $M_{G,0}$ reduces the absolute value of the median color difference. This trend is consistent with a contribution from a hot disk. The magnitude of the residual difference depends on the choice of comparison stars and the adopted-class restriction (Section~\ref{sec:matched}), but all quoted residual confidence intervals include zero. The intervals exclude uncertainty due to rematching. The comparison cannot establish a causal relation between accretion luminosity and disk geometry.

\subsection{Selection effects and limitations}
At a given fractional amplitude, weak nSHs are easier to detect in brighter stars. Surveys also differ in duration, sampling, and sensitivity. Detection thresholds may thus contribute to the observed color and luminosity differences, and the sample cannot yield the intrinsic incidence of nSHs. Gaia observations and nSH searches may cover different accretion states. Bright outbursts can raise the mean Gaia flux \citep{Abril2020}, so a dwarf nova may lie in the nova-like region even without a persistent change in its disk. Orbital inclination affects the projected disk area and observed flux, but the inclination distributions of the two samples are unknown. Stream impacts seen against the disk may also make a disk tilt easier to detect at some inclinations. Our extinction estimates rely on temperature-independent coefficients and a dust map of limited extent. The overall differences persist in tests with fixed samples and after excluding stars with high extinction (Appendix~\ref{app:robust}), although these tests cannot exclude local errors. Finally, only three of the 59 nSH systems retain their original comparison star after matching in absolute magnitude. This change in the comparison sample limits the interpretation of the smaller color difference.

\section{Conclusions}
We compared the Gaia DR4 colors and absolute magnitudes of 87 CVs with reported nSHs and 2360 comparison objects, correcting for extinction and applying a tentative per-source parallax bias correction. The nSH systems are bluer and brighter: their mean color is 0.34 versus 0.69 mag, and their mean $M_{G,0}$ is 5.98 versus 9.23 mag. The median colors are 0.301 and 0.595 mag, and the median absolute magnitudes are 5.63 and 9.53 mag. Two-sample Kolmogorov--Smirnov tests give $D=0.377$ for color and $D=0.691$ for $M_{G,0}$, with $p<10^{-10}$ for both. The blue, bright offset persists after period matching within both dwarf novae and nova-like variables. Most nSH dwarf novae lie within the comparison nova-like ellipse: 40 of 43 (93.0\%), versus 595 of 1581 comparison objects (37.6\%). The excess persists after common quality cuts and after exclusion of Z Cam systems (21 of 24, or 87.5\%, versus 519 of 1493, or 34.8\%). For the 63 period-matched pairs, the median differences are $-0.405$ mag in color and $-1.436$ mag in $M_{G,0}$; restricting the matches to the same broad adopted class gives $-0.228$ and $-0.961$ mag. Further matching in absolute magnitude reduces the color difference for the same 59 nSH systems from $-0.364$ to $-0.033$ mag, but only three retain their original comparison star. The residual therefore depends on the choice of comparison stars. Alternative dust maps and extinction calibrations preserve the overall result. An empirical relation for the corrected comparison CVs links orbital period to color and absolute magnitude with a residual standard deviation of 0.26 in $\ln P$.

These results suggest stronger optical emission from a hot accretion disk or a higher accretion state, while variability, disk geometry, and selection effects may also contribute. They provide a population benchmark for testing models of tilted, precessing disks, for interpreting nSH discoveries from current and future surveys, and for tracing accretion-disk evolution in CV populations.


\begin{acknowledgements}
We gratefully acknowledge support from the National Natural Science Foundation of China (Grant Nos. 12503040, 12603101, and 12303040); the Postdoctoral Fellowship Program of CPSF (Grant No. GZB20260766); the National Key R\&D Program of China (Grant No. 2022YFE0116800); the Yunnan Fundamental Research Projects (Grant Nos. 202601AT070222, 202501AS070055, 202503AP140013, 202201AT070092, and 202401AT070143); the China Manned Space Program (Grant No. CMS-CSST-2025-A16); the International Partnership Program of the Chinese Academy of Sciences (Grant No. 020GJHZ2023030GC); and the 2022 CAS ``Light of West China'' Program.

We used the International Variable Star Index of the American Association of Variable Star Observers and thank its contributors. We used the German Astrophysical Virtual Observatory data center for the DR2 and DR3 searches. We acknowledge ESA/Gaia/DPAC for data from ESA's Gaia mission (\url{https://www.cosmos.esa.int/gaia}) and processing by the Gaia Data Processing and Analysis Consortium (\url{https://www.cosmos.esa.int/web/gaia/dpac/consortium}). National institutions, especially those participating in the Gaia Multilateral Agreement, funded DPAC. This work used the 3-D extinction maps and data products of \citet{Edenhofer2024}.
\end{acknowledgements}

\clearpage
\apptablenumbers
\appendix

\section{Robustness of the Photometric Corrections}\label{app:robust}

\subsection{Summary of Photometric-Correction Robustness}\label{app:summary}
The nSH systems remain bluer and brighter after the photometric corrections. The small reduction in the differences between the two samples is mainly due to extinction. The parallax bias correction leaves the colors unchanged and has little effect on the difference in absolute magnitude. We obtain the same qualitative result for different extinction calibrations, map coverages, distance estimates, and matching criteria (Table~\ref{tab:3}).

\begin{table*}[!ht]
\centering
\caption{Sample Medians under Alternative Extinction and Parallax Treatments}\label{tab:3}
\small
\setlength{\tabcolsep}{4.2pt}
\begin{tabular}{lrrrrr}
\hline\hline
Sample & $N_{\rm nSH}/N_{\rm cmp}$ & $\widetilde C_{\rm nSH}$ & $\widetilde C_{\rm cmp}$ & $\widetilde M_{\rm nSH}$ & $\widetilde M_{\rm cmp}$\\
\hline
\csname @@input\endcsname table3.tex
\hline
\end{tabular}
\tabnote{$\widetilde C$ and $\widetilde M$ denote the median color and absolute magnitude of each sample in magnitudes. We subtract the comparison median from the nSH median using unrounded values. Rows 1, 2, and 5 give the observed $C$ and uncorrected $M_G$ (row 5 changes only the map coverage and retains the observed parallax). The remaining rows include the extinction correction and, where indicated, the parallax bias correction. Row 1 gives the parent sample (110/3450). Rows 2--4 give results for the same 87/2360 stars without corrections, with extinction correction alone, and with both corrections, respectively. Rows 5--6 use the lower-resolution 2 kpc reconstruction alone. The KS tests give $p_C<1.3\times10^{-10}$ and $p_M<3\times10^{-26}$.}
\end{table*}

\begin{figure*}[!ht]
\centering
\includegraphics[width=.88\textwidth]{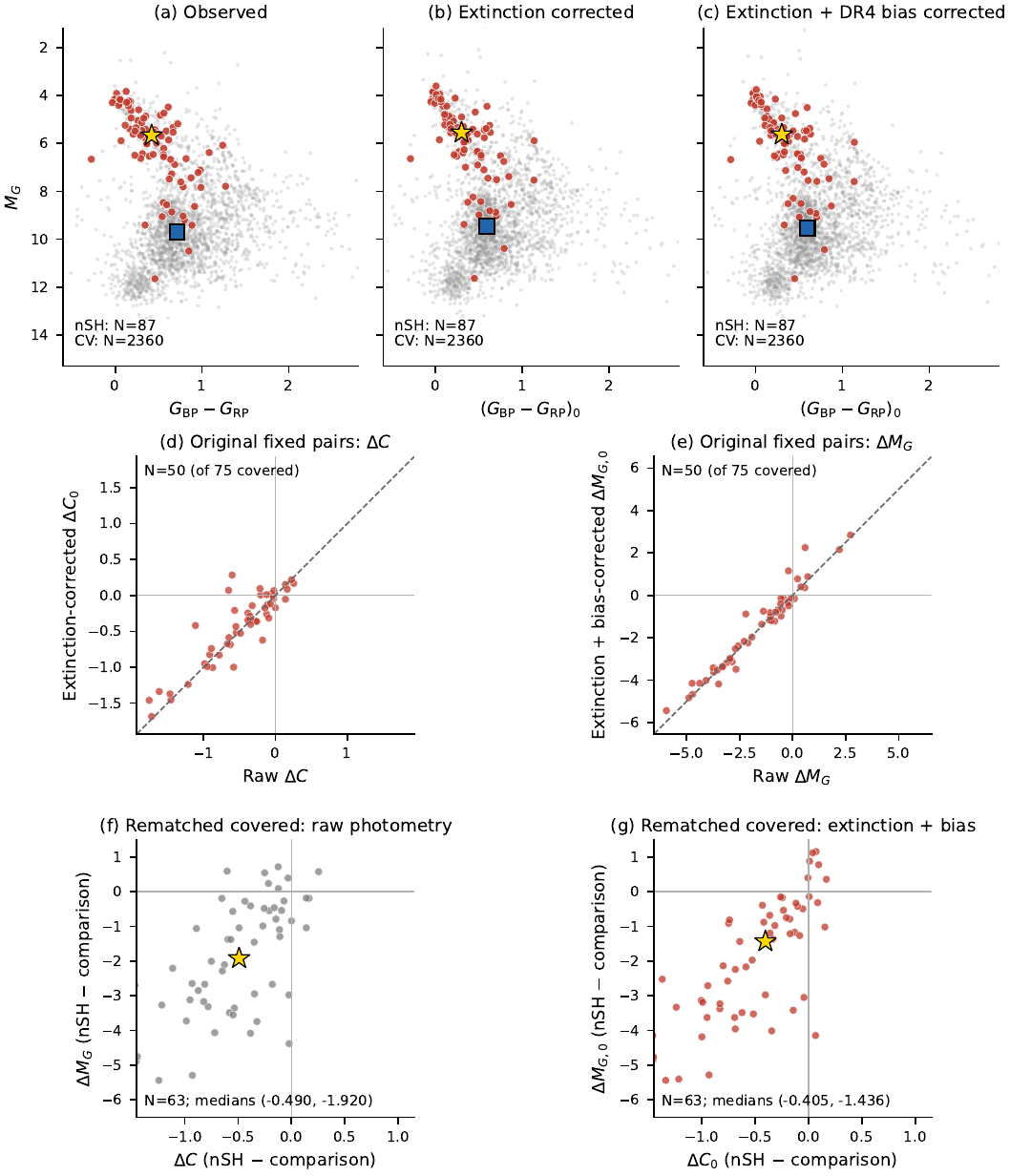}
\caption{Effects of extinction and parallax bias. Panels (a)--(c) show the same 87 nSH systems (red) and 2360 comparison stars (gray) before correction (a), after correcting for extinction alone at the observed parallax (b), and after correcting for both extinction and Gaia DR4 parallax bias (c). Black-outlined stars and squares mark medians. For the 50 of the original 75 pairs covered by the main map, panels (d,e) compare uncorrected differences with differences in dereddened color (d) and fully corrected $M_{G,0}$ (e). Dashed lines indicate equality. Panels (f,g) show the 63 rematched pairs before (f) and after (g) both corrections. Yellow stars mark medians.}\label{fig:C1}
\end{figure*}

Table~\ref{tab:3} and Figure~\ref{fig:C1} compare the photometry before and after correction. For the same stars covered by the main map, the difference in median color changes by only 0.0009 mag. The difference in median absolute magnitude changes from $-4.029$ to $-3.907$ mag. The unrounded medians give a reduction of 0.121 mag, or 3.0\%. Although the magnitude difference decreases by only 3.0\%, the corresponding $G$-band flux ratio falls from 40.88 to 36.55, a decrease of about 10.6\%. Correcting for extinction alone gives a difference of $-3.916$ mag. The parallax correction accounts for the remaining 0.008 mag based on unrounded values. The two-sample KS tests give $D_C=0.377$ and $D_M=0.691$, both with $p<10^{-10}$. The median differences remain similar with the 2 kpc map or alternative coefficients. Across six calibrations, they range from $-0.296$ to $-0.280$ mag in color, from $-3.951$ to $-3.886$ mag in $M_G$ after correcting for extinction alone, and from $-3.928$ to $-3.874$ mag in $M_{G,0}$ after both corrections. We test coefficients for 5000 and 10000 K, extinction scale factors of 0.7 and 1.3, and the Schlegel--Finkbeiner--Davis (SFD) factor $1/0.834$. These tests give no formal error estimate. Only 55 comparison stars and no nSH systems exceed the empirical limit $E(B-V)=0.5$ mag. Excluding them gives a comparison mean color of 0.680 mag and mean absolute magnitude of 9.291 mag, with KS statistics of 0.374 and 0.703. For the full samples covered by the main map, the corrections change the mean differences from $-0.369$ to $-0.350$ mag in color and from $-3.298$ to $-3.253$ mag in absolute magnitude.

The radial bin centers of the main map span 68.81--1244.60 pc. We interpolate linearly in the logarithm of cumulative extinction between adjacent centers along each sight line, without extrapolation, and use HEALPix bilinear weights for angular interpolation. At the observed inverse-parallax distances, the map covers 87 nSH systems and 2360 comparison objects. The remaining 23 and 1090 objects stay in the catalog. For the sensitivity tests alone, we use samples of 104/3062 stars at uncorrected distances (2 kpc map), 87/2465 at $d_{\rm corr}$ (main map), and 107/3170 at $d_{\rm corr}$ (2 kpc map). Pair matching requires a unique, unshared Gaia counterpart with measured $G$ and $C$, $\varpi/\sigma_\varpi>5$, renormalized unit weight error (RUWE) $<1.4$, and separation within $2.16^{\prime\prime}$ after proper-motion propagation. Both the astrometric and $G$-band reliability flags must be false and the blended flag must be zero. We reject sources with missing flags. Of the parent nSH sample, 99 systems pass the basic cuts and 94 meet the common selection criteria. Requiring map coverage leaves a fixed sample of 77 nSH systems and all 2360 comparison objects. We adopt nSH orbital periods from \citet{Bruch2026} and comparison timescales from the TESS catalog of \citet{Dag2026} (CCC) and VSX. We convert CCC frequencies using $P=24/f$ and match CCC sources to VSX within $2.16^{\prime\prime}$. CCC proxies enter only the timescale distribution and are excluded from the period relation in Appendix~\ref{app:B2}. Otherwise we use numerical VSX periods, although these alone do not establish orbital modulation. Pair matching uses numerical VSX periods for both samples.

Correcting only for parallax bias changes the median $M_G$ of the parent sample from 5.589 to 5.697 mag for the nSH systems and from 8.696 to 8.784 mag for the comparison objects. The difference between the medians changes from $-3.107$ to $-3.087$ mag, while the colors remain unchanged. For the stars covered by the main map, the two sample medians increase by $+0.064$ and $+0.067$ mag, respectively. The median changes for individual stars are $+0.072$ and $+0.064$ mag. A single offset would neglect the variation in parallax bias from $-0.074$ to $-0.020$ mas among sources.

Figure~\ref{fig:C1}(d--g) separates the effects of photometric corrections, map coverage, and rematching. For the 50 original pairs covered by the main map, the corrections change the median differences from $(\Delta C,\Delta M_G)=(-0.368,-1.237)$ to $(\Delta C_0,\Delta M_{G,0})=(-0.341,-1.182)$ mag. For the 67 pairs covered by the 2 kpc map, the medians change from $(-0.383,-1.378)$ to $(-0.344,-1.237)$ mag. Individual differences can change sign, but the medians remain negative. Rematching stars within the main map gives 63 period-matched pairs, 47 with the original comparison star. The pairs are identical before and after the corrections. The uncorrected median differences are $-0.490$ and $-1.920$ mag. Section~\ref{sec:matched} gives the corrected values. Adding the magnitude constraint gives 58 pairs before correction and 59 after correction. The 2 kpc map covers 67 of the original 75 period-matched pairs. Rematching all eligible stars within the 2 kpc map gives 71 pairs, 66 with the original comparison star. For the 63 corrected period-matched pairs, the median color differences are similar in the two hemispheres ($-0.475$ mag for 46 northern and $-0.336$ mag for 17 southern targets).

In the main analysis, we estimate extinction at the inverse of the observed parallax even when we correct the parallax for bias. The corrected distances are shorter by median fractions of 3.26\% for the nSH systems and 2.91\% for the comparison stars. Querying the map at $d_{\rm corr}$ retains all 87/2360 stars and adds 105 comparison objects (87/2465). For the original stars, the median changes are $\Delta E(B-V)=-0.00055$ and $-0.00037$ mag and $\Delta M_{G,0}=+0.0013$ and $+0.0009$ mag, respectively. The changes are larger for a few stars. The 95th percentiles of $|\Delta E(B-V)|$ are 0.0065 and 0.0096 mag. The largest changes are 0.160 mag for V751 Cyg (from 0.371 to 0.211 mag) and 0.227 mag for one comparison star. The enlarged sample gives median differences of $-0.295$ mag in color and $-3.814$ mag in absolute magnitude. At $d_{\rm corr}$, the extended map covers 107/3170 stars and gives differences of $-0.293$ and $-3.266$ mag. The signs and approximate sizes of the median differences are thus preserved. The KS tests compare the full distributions. Since the sample includes 105 additional comparison stars, this test also reflects the change in sample membership. Local extinction errors and selection effects remain possible. The main map is limited to nearby stars and excludes 23 nSH systems. The bias model is tentative. We do not apply a Lutz--Kelker correction or derive a formal error budget. Reapplying the signal-to-noise cut to the existing sources adds only RR Cha (4.742 to 5.304), which lies outside the map.

\section{Uncorrected Cross-Release Photometry}\label{app:gaia}
\begin{figure*}[!ht]
\centering
\includegraphics[width=.92\textwidth]{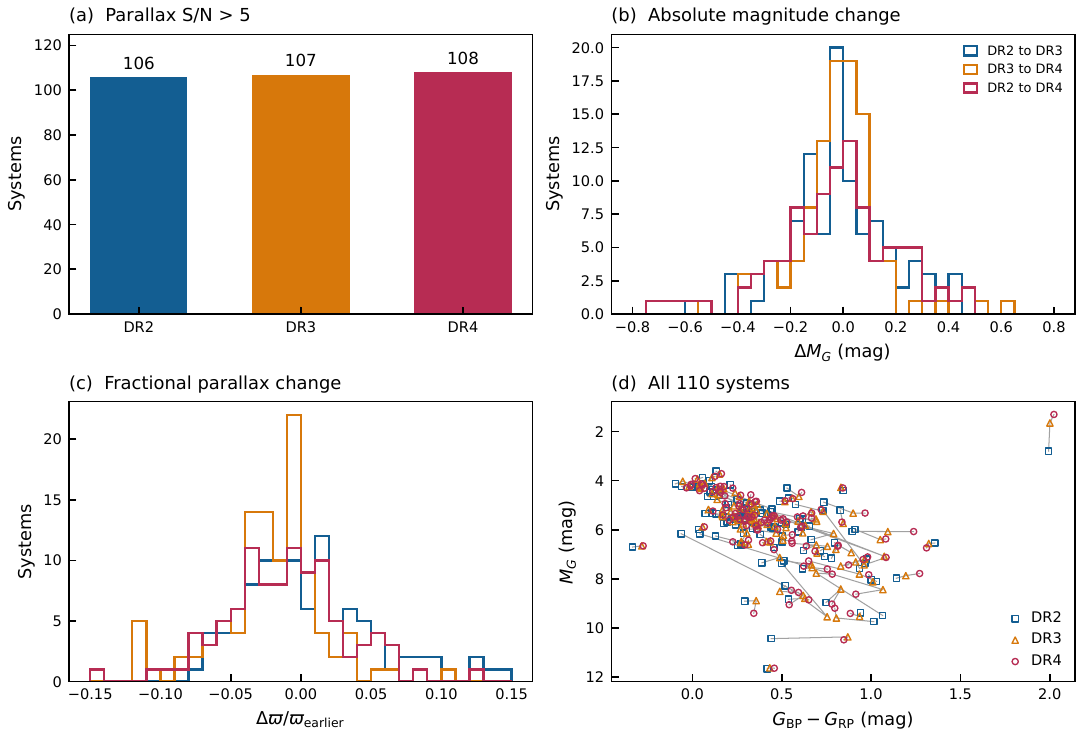}
\caption{Uncorrected Gaia photometry across releases. Panel (a) shows nSH systems with usable absolute magnitudes and parallax signal-to-noise ratios above five. Panels (b,c) show changes in absolute magnitude (later minus earlier) and fractional parallax changes for systems satisfying the cuts in both releases. Panel (d) traces the same 110 systems. Medians include points outside the plotted ranges.}\label{fig:A1}
\end{figure*}

Here we compare the uncorrected Gaia measurements across releases. These data are separate from the corrected analysis. We matched the same input positions independently to DR2, DR3, and DR4 \citep{GaiaDR2,GaiaDR3,Gaia2026}. For the first two releases, we used the German Astrophysical Virtual Observatory (GAVO) tables \texttt{gaia.dr2light} and \texttt{gaia.dr3lite}, respectively. We applied the same angular limits and propagated the positions from epochs 2015.5 and 2016.0. Four positions have multiple candidates in DR2, five in DR3, and six in DR4. We adopt the nearest candidate in each release and compare the uncorrected photometry for each input target (Figure~\ref{fig:A1}). A change in the nearest counterpart between releases can thus mimic a change in brightness.

Requiring a usable absolute magnitude and $\varpi/\sigma_\varpi>5$ without a RUWE cut leaves 106, 107, and 108 systems in DR2, DR3, and DR4, respectively. For the three pairs of releases, 106, 107, and 106 systems meet these criteria in both releases. The median values of $\Delta M_G$ are $-0.018$, $-0.025$, and $-0.020$ mag, and the median fractional changes in parallax are $-0.0006$, $-0.0155$, and $-0.0119$, respectively. Restricting the comparison to systems with a single candidate in each release gives median magnitude differences of $-0.024$, $-0.025$, and $-0.027$ mag. V344 Lyr shows the largest change. Between DR2 and DR4, its mean $G$ magnitude changed from 16.30 to 18.83 mag and its parallax from 0.940 to 1.108 mas, giving $\Delta M_G=+2.89$ mag.

\section{Corrected Properties of the Comparison CVs}\label{app:population}
\subsection{Period Coverage and Photometry by Subtype}\label{app:B1}

\begin{figure*}[!ht]
	\centering
	\includegraphics[width=.94\textwidth]{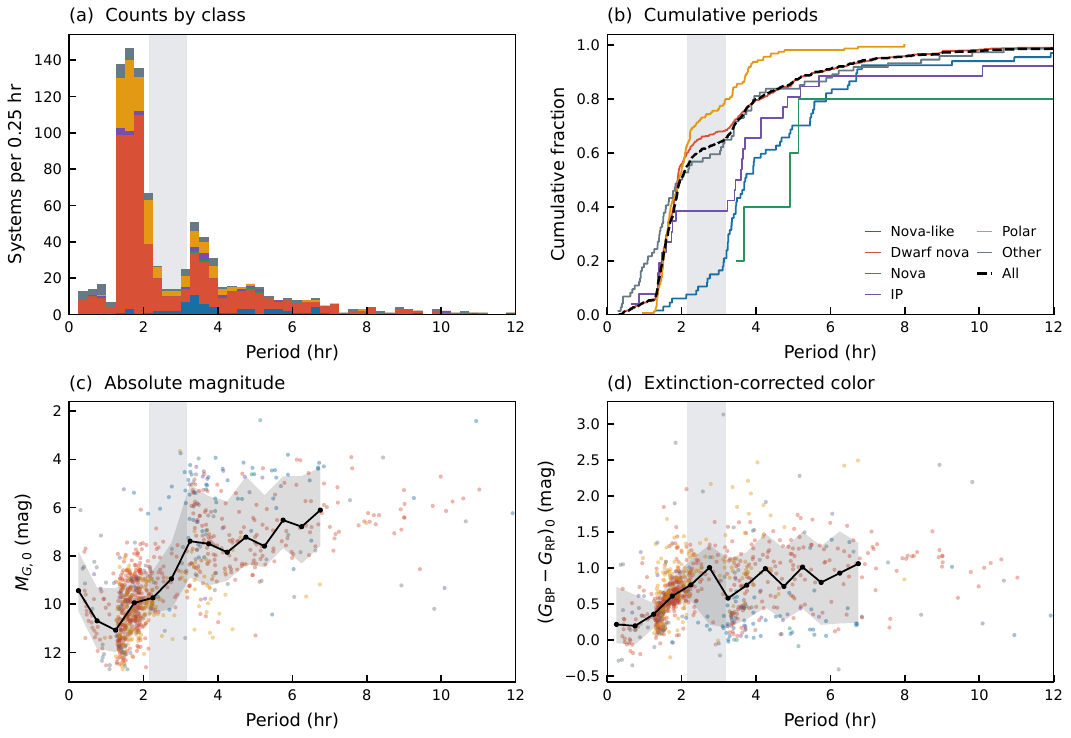}
\caption{Adopted timescales for 931 comparison objects. Panels (a,b) show stacked counts (0.25 hr bins) and normalized cumulative distributions by subtype and for the full sample. Panels (c,d) show $M_{G,0}$ and corrected color versus timescale. Black points and shaded bands give medians and 16th--84th percentiles in 0.5 hr bins containing at least 12 objects. Vertical shading marks the period gap. Twelve objects above 12 hr are omitted from (a,c,d) but included in (b).}\label{fig:B1}
\end{figure*}

Of the 2360 comparison objects covered by the main dust map, 931 have adopted timescales between 0.05 and 24 hr (Figure~\ref{fig:B1}). This sample includes all 42 proxy signals. The median timescale is 1.97 hr, with 515 objects below the period gap, 94 in the gap, and 322 above it. The sample comprises 599 dwarf novae, 67 nova-like variables, 160 polars, 26 intermediate polars, five novae, and 74 other CVs and candidates.

Below and above the period gap, the respective medians are 10.19 and 7.01 mag in $M_{G,0}$, 0.54 and 0.85 mag in $C_0$, and 445 and 682 pc in parallax-corrected distance. Since subtype fractions and distances vary with period, this trend cannot be interpreted as a monotonic temperature sequence.

\clearpage
\subsection{An Empirical Period Relation in the Corrected Color--Magnitude Diagram}\label{app:B2}

\begin{figure*}[!ht]
\centering
\includegraphics[width=.96\textwidth]{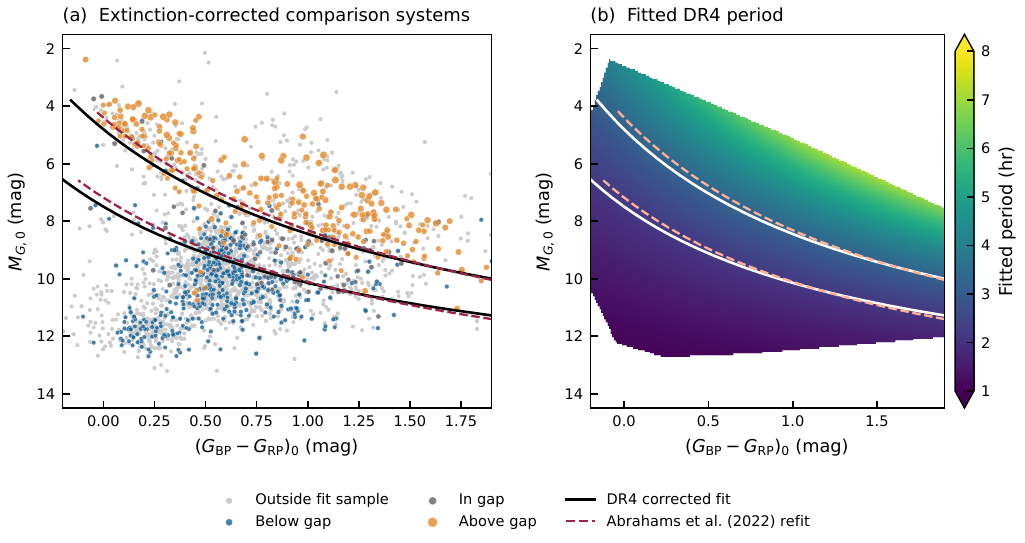}
\caption{Period distribution in the corrected color--magnitude diagram. Panel (a) shows 2281/2360 comparison objects, including 819/835 systems used in the fit. Colors indicate the position of each period relative to the gap, and symbol size increases with period. Gray points represent objects excluded from the fit. Panel (b) shows the fitted DR4 periods within the convex hull of the corrected sample used in the fit. The color scale saturates below 1 hr and above 8 hr. Solid curves mark the 2.15 and 3.18 hr contours of the corrected fit. For comparison, the dashed curves show our refit to the 622 systems with uncorrected EDR3 photometry from \citet{Abrahams2022}, restricted to their convex hull.}\label{fig:B2}
\end{figure*}

We adopt the functional form of \citet{Abrahams2022} to describe the corrected comparison sequence (Figure~\ref{fig:B2}). We replace CCC proxies with numerical VSX periods where available and exclude the remaining proxies. Requiring $70~{\rm min}<P<8~{\rm hr}$ and main-map coverage leaves 835 comparison systems. We use CCC orbital frequencies for 345 systems and VSX periods for 490, including 30 proxy replacements. This is the only fit to the corrected data. For comparison, we refit the relation of \citet{Abrahams2022} using the 622 systems satisfying the same period cut and their uncorrected EDR3 colors and absolute $G$ magnitudes. We plot this fit as dashed curves within the convex hull of the EDR3 sample.

For the corrected DR4 sample, we define $X=C_0/C_0^{\rm med}$ and $Y=M_{G,0}/M_{G,0}^{\rm med}$. An ordinary least-squares fit gives
\begin{equation}
\ln(P/{\rm hr})=b_0+b_X X+b_Y Y+b_{XY}XY .\label{eq:periodfit}
\end{equation}
The sample medians are $(C_0^{\rm med},M_{G,0}^{\rm med})=(0.6158,9.3028)$ mag. In the order given in Equation~\eqref{eq:periodfit}, the fitted coefficients are $(1.857,0.766,-1.355,-0.485)$. The standard deviation of the residuals is 0.2606 in $\ln P$, corresponding to 0.1132 dex in $\log_{10}P$. We use this relation only to describe the period distribution of the corrected comparison sample. All pairs in Figure~\ref{fig:4} are matched using catalog periods.

\clearpage
\bibliographystyle{aasjournalv7}
\bibliography{refs}

\end{document}